\documentclass[a4paper, 10pt, twocolumn]{article} 
\usepackage[british]{babel}
\usepackage{microtype}
\usepackage{amsmath,amsfonts,amsthm}
\usepackage[svgnames,table]{xcolor}
\definecolor{GammaDarkGreen}{rgb}{0.113,0.278,0.2745}
\definecolor{GammaCharcoal}{rgb}{0.0706, 0.0706, 0.0706}
\definecolor{GammaRed}{HTML}{B71325}
\definecolor{GammaGreen}{HTML}{004846}
\usepackage{booktabs}
\usepackage{comment}
\usepackage{lastpage}
\usepackage{graphicx}
\usepackage{enumitem}
\setlist{leftmargin=*,itemsep=0.4ex,parsep=0ex,topsep=0.8ex,partopsep=0ex}
\setlist[itemize]{label=\color{GammaRed}$\triangleright$}
\usepackage{sectsty}
\chapterfont{\normalfont\Large\color{GammaRed}}
\sectionfont{\normalfont\Large\color{GammaRed}}
\subsectionfont{\normalfont\large\color{GammaCharcoal}}
\subsubsectionfont{\normalfont\normalsize\color{GammaGreen}}

\usepackage{subfig}

\usepackage{caption}
\DeclareCaptionLabelFormat{abbrevfig}{\color{GammaRed}Fig.\ #2}
\DeclareCaptionLabelFormat{abbrevtab}{\color{GammaRed}Tab.\ #2}
\usepackage[pdftex]{hyperref}
\pdftrailerid{}
\hypersetup{colorlinks=true,linkcolor=GammaDarkGreen,citecolor=GammaDarkGreen,filecolor=GammaDarkGreen,urlcolor=GammaDarkGreen}

\addto\extrasenglish{%
}

\usepackage{geometry}
\usepackage[utf8]{inputenc}
\usepackage[T1]{fontenc}
\IfFileExists{nimbusmononarrow.sty}{\usepackage{nimbusmononarrow}}{}
\usepackage{tgheros}
\usepackage{sansmath}
\usepackage{fancyhdr}
\usepackage{titling}

\newcommand{\authorstyle}[1]{{\large\color{GammaCharcoal}#1}}
\newcommand{\institution}[1]{{\footnotesize\itshape\color{GammaDarkGreen}#1\/}}

\pretitle{%
    \noindent
    \begin{minipage}[t]{0.63\textwidth}\vspace{20pt}
        \LARGE\color{GammaRed}
}

\posttitle{%
    \end{minipage}%
    \hfill
    \begin{minipage}[t]{0.33\textwidth}\vspace{-50pt}
        \raggedleft
        \includegraphics[width=\linewidth]{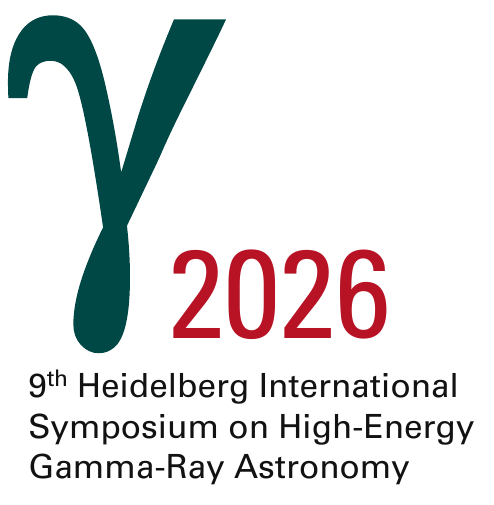}
    \end{minipage}%
}

\preauthor{\color{GammaDarkGreen}}
\postauthor{}
\predate{\begin{flushleft}\large\color{GammaRed}}
\postdate{\par\end{flushleft}}

\usepackage{lettrine}
\usepackage{xstring}
\newcommand{\initial}[1]{\lettrine[lines=2,findent=4pt,nindent=0pt]{\color{GammaRed}\emph{#1}}{}}
\newcommand{\lettrineabstract}[1]{\StrLeft{#1}{1}[\firstletter]\initial{\firstletter}\emph{{\StrGobbleLeft{#1}{1}}}}

\usepackage[backend=bibtex,style=numeric-comp,sorting=none,giveninits=true,citestyle=numeric]{biblatex}
\usepackage[autostyle=true]{csquotes}

\usepackage{lipsum}  

\title{
    Calibration and Characterization of PANOSETI Telescopes for Ultra-High-Energy Gamma-Ray Detection
}

\author{
	\authorstyle{Y.~Popovych\textcolor{GammaDarkGreen}{\textsuperscript{1}}, A.~Brown\textcolor{GammaDarkGreen}{\textsuperscript{2}}, S.~Fegan\textcolor{GammaDarkGreen}{\textsuperscript{3}}, L.~Fiedler\textcolor{GammaDarkGreen}{\textsuperscript{1}}, B.~Godfrey\textcolor{GammaDarkGreen}{\textsuperscript{4}}, J.~Holder\textcolor{GammaDarkGreen}{\textsuperscript{5}}, P.~Horowitz\textcolor{GammaDarkGreen}{\textsuperscript{6}}, A.W.~Howard\textcolor{GammaDarkGreen}{\textsuperscript{7}}, A.~Johnson\textcolor{GammaDarkGreen}{\textsuperscript{2}}, N.~Korzoun\textcolor{GammaDarkGreen}{\textsuperscript{1}}, W.~Liu\textcolor{GammaDarkGreen}{\textsuperscript{4}}, J.~Maire\textcolor{GammaDarkGreen}{\textsuperscript{2}}, E.~Pueschel\textcolor{GammaDarkGreen}{\textsuperscript{1}}, N.~Rault-Wang\textcolor{GammaDarkGreen}{\textsuperscript{4}}, S.~Ravikularaman\textcolor{GammaDarkGreen}{\textsuperscript{1}}, D.~Werthimer\textcolor{GammaDarkGreen}{\textsuperscript{4}}, S.A.~Wright\textcolor{GammaDarkGreen}{\textsuperscript{2}}}
	\newline\newline
    {\footnotesize
        \textsuperscript{\color{GammaDarkGreen}1}\institution{Astronomisches Institut, Ruhr-Universität Bochum, Universitätsstr. 150, Bochum, 44801, Germany}\\
        \textsuperscript{\color{GammaDarkGreen}2}\institution{Department of Astronomy \& Astrophysics, University of California San Diego, 9500 Gilman Dr, La Jolla, 92093, USA}\\
        \textsuperscript{\color{GammaDarkGreen}3}\institution{Laboratoire Leprince-Ringuet, CNRS/IN2P3, École Polytechnique, Institut Polytechnique de Paris, Palaiseau, 91120, France}\\
        \textsuperscript{\color{GammaDarkGreen}4}\institution{Department of Astronomy, University of California Berkeley, 501 Campbell Hall, Berkeley, 94720, USA}\\
        \textsuperscript{\color{GammaDarkGreen}5}\institution{Department of Physics and Astronomy and the Bartol Research Institute, University of Delaware, 104 The Green, Newark, 19716, USA}\\
        \textsuperscript{\color{GammaDarkGreen}6}\institution{Department of Physics, Harvard University, 17 Oxford St, Cambridge, 02138, USA}\\
        \textsuperscript{\color{GammaDarkGreen}7}\institution{Department of Astronomy, California Institute of Technology, 1200 E. California Blvd., Pasadena, 91125, USA}\\
    }\\
}

\date{\today}
\newcommand{\website}{\href{https://plan.events.mpg.de/event/543/}{Proceedings of the 9th Heidelberg Gamma-Ray Symposium}} 

\begin{document}
\sansmath\maketitle
\thispagestyle{fancy}

\lettrineabstract{Detecting ultra-high-energy (UHE) gamma rays requires instrumenting large effective areas, which motivates the deployment of arrays of compact, cost-effective imaging atmospheric Cherenkov telescopes (IACTs).\\
The Panoramic Search for Extraterrestrial Intelligence (PANOSETI) implements this approach using small IACTs equipped with 0.5 m Fresnel lenses and 1024-pixel silicon photomultiplier (SiPM) cameras at Palomar Observatory. Each telescope provides a field of view (FoV) of approximately 10°, enabling observations of large sky regions and supporting a broad range of applications both within and beyond gamma-ray astronomy, including searches for ultra-heavy dark matter for the Dark100 project. The concept is designed to scale to large arrays, enabling coverage of very large effective areas.\\
A detailed understanding of the detector response, including optics, mechanical alignment, and focal plane electronics, is essential for reliable event reconstruction and gamma-hadron separation. We present results from calibration and characterization campaigns performed in laboratory and field environments, including test bench measurements, photoelectron (PE) calibration, and characterization of the optical point spread function (PSF), as well as studies of detector stability and uniformity.\\
These efforts establish the basis for consistent performance across multiple units and demonstrate the viability of a cost-effective, wide-field IACT array for gamma-ray astronomy at the highest energies.}

\section{Introduction}

Very-high-energy (VHE) gamma-ray astronomy is currently dominated by two ground-based detection techniques: imaging atmospheric Cherenkov telescopes (IACTs), as employed by VERITAS \cite{VERITAS}, H.E.S.S. \cite{HESS}, and MAGIC \cite{MAGIC}, and extensive air shower arrays, such as HAWC \cite{HAWC} and LHAASO \cite{LHAASO}. The ultra-high-energy (UHE) regime above 100 TeV is currently primarily accessible to extensive air shower arrays, particularly LHAASO. Due to the rapidly decreasing gamma-ray flux with increasing energy, observations at these energies require large effective areas. At the same time, the increasing Cherenkov light yield of atmospheric particle showers allows for their detection using telescopes with relatively small optical apertures.

\begin{figure*}[t]
    \centering
    \includegraphics[width=\textwidth]{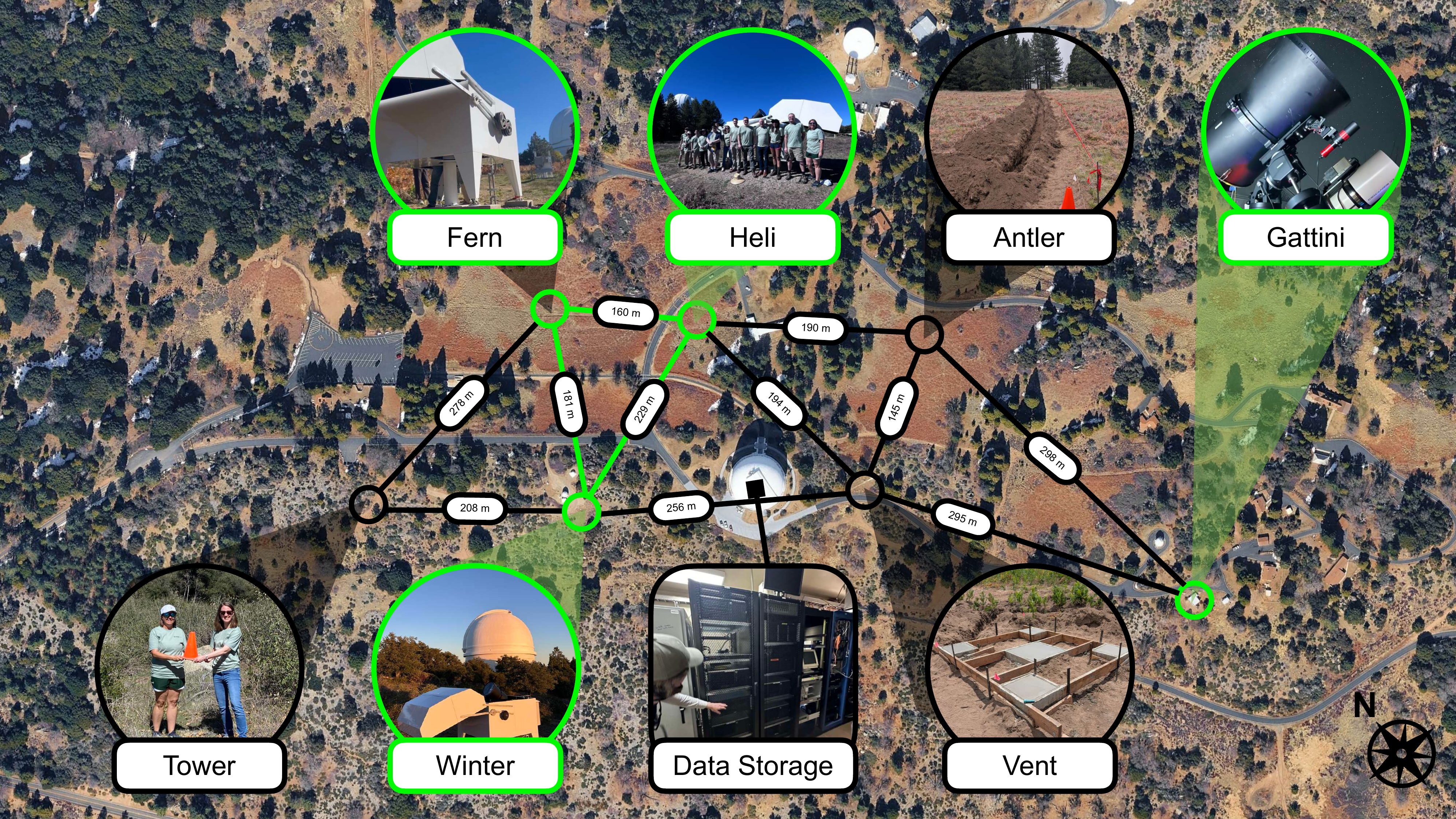}
    \caption{Layout of the PANOSETI telescope array at Palomar Observatory. The telescopes marked in green (\textit{Gattini, Winter, Fern, Heli}) are operational, while \textit{Tower, Antler}, and \textit{Vent} are currently being deployed \cite{Nick_gamma26}.}
    \label{fig:palomar}
\end{figure*}

The Panoramic Search for Extraterrestrial Intelligence (PANOSETI) exploits this by pursuing the development of large arrays of compact, cost-effective IACTs. Originally developed for the search for extraterrestrial intelligence (SETI), these telescopes feature a compact design and low cost, facilitating the deployment of large-scale arrays with effective areas on the order of a square kilometers.

The ability to detect optical signals on timescales ranging from nanoseconds to seconds enables a broad range of scientific applications, including:

\begin{itemize}
    \item UHE gamma-ray astronomy
    \item Searches for ultra-heavy dark matter \cite{Sruthi_gamma26}
    \item Optical SETI \cite{Alyssa_SPIE}
    \item Studies of optical transients and variable sources
    \item Time domain astronomy.
\end{itemize}

\section{Telescope Design and Array Layout}
The PANOSETI telescope array is located at Palomar Observatory in California at an altitude of approximately 1700 m. The array layout (see \autoref{fig:palomar}) is determined by the existing infrastructure at the site and simulation studies aimed at maximizing the effective area. Currently, four telescopes are operational, three of which are primarily used for gamma-ray studies, with baselines ranging from 150 to 250 m. Three additional telescopes are currently being deployed, expanding the array to a total of seven telescopes, collectively referred to as the \textit{Dark100} array. Further details on simulation studies and observations can be found in \cite{Nick_gamma26}.

Each telescope is housed in a remotely operated enclosure equipped with twilight and rain sensors to enable fully robotic observations in the future. Incoming light is focused by a Fresnel lens with a diameter of 0.46 m onto a 1024-pixel silicon photomultiplier (SiPM) camera located at the rear of the 80 cm long metallic housing. The telescope has a field of view (FoV) of approximately $10^{\circ} \times 10^{\circ}$, corresponding to an angular pixel size of approximately $0.31^{\circ} \times 0.31^{\circ}$. The camera is divided into four quadrants, each comprising four $8 \times 8$-pixel SiPM arrays. Each quadrant is equipped with a dedicated quadrant board (QUABO) hosting four \textit{MAROC 3A} chips \cite{MAROC} responsible for triggering and signal readout. The telescope is installed on an equatorial mount and equipped with a guide camera to ensure precise source tracking. Further details on the mechanical and electronic design are provided in \cite{Panoseti_mecha, Panoseti_elec}.

\subsection{Signal Propagation}\label{chap:signal}

\begin{figure}[t]
    \centering
    \includegraphics[width=\linewidth]{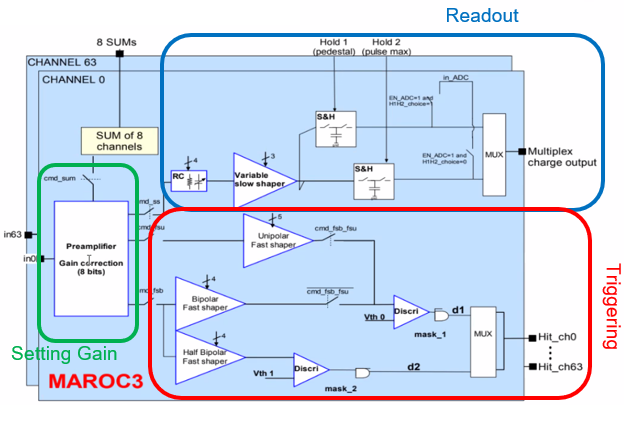}
    \caption{Schematic of the signal propagation through a single MAROC channel, showing the trigger and readout paths.}
    \label{fig:maroc}
\end{figure}

The signal propagation through a single MAROC channel is illustrated in \autoref{fig:maroc}. The incoming SiPM pulse first passes through a preamplifier with an individually adjustable gain for each pixel. The amplified signal is then split into a trigger and a readout path. In the trigger path, the signal passes through a fast bipolar or unipolar shaper, resulting in a rise time of approximately 5 ns. A trigger is generated when the shaped signal crosses a predefined threshold on its rising edge. The trigger threshold is set in digital-to-analog converter (DAC) counts and must be calibrated in units of photoelectrons (PE).

In the readout path, the signal passes through a slow shaper, resulting in a rise time of approximately 50 ns. Following a trigger, the amplitude of the shaped readout signal is sampled at a configurable delay relative to the trigger time and digitized in analog-to-digital converter (ADC) counts. Ideally, the sampling delay is chosen such that the waveform is sampled close to its maximum.

Each QUABO operates independently of the other three in terms of trigger generation. When a trigger is generated by one QUABO, it is distributed to the remaining three, enabling the readout of the entire camera. This introduces an additional sampling delay of approximately 10 ns in the non-triggering QUABOs.

\section{Calibration Measurements}
This section describes the procedures for the PE calibration of the trigger and readout paths, based on laboratory and on-site measurements. Complementary measurements and results are presented in \cite{Jerome_SPIE}.

\subsection{Trigger}
\begin{figure*}[t]
\centering
\includegraphics[width=\linewidth]{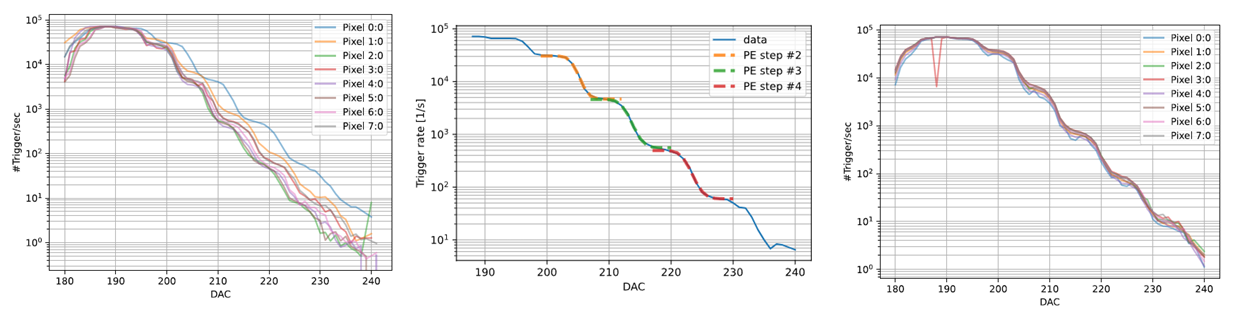}
\caption{PE calibration of the trigger threshold. Left: Dark rate as a function of the trigger threshold for all channels. Center: Error function fits to the PE transitions. Right: Individual preamplifier gains adjusted to equalize the trigger sensitivity across all channels.}
\label{fig:trigger}
\end{figure*}

To calibrate the trigger threshold, the dark rate of each pixel is measured under light-tight laboratory conditions as a function of the threshold in DAC counts. With increasing threshold, the dark rate decreases in discrete steps at approximately regular intervals (see \autoref{fig:trigger}). These transitions occur when the threshold exceeds the signal amplitude corresponding to a given number of PE, requiring a higher pulse amplitude to generate a trigger and thereby reducing the trigger rate. The DAC value of each transition is determined by fitting a scaled and shifted error function
\begin{equation}
f(x;a,b,c,d) = a \cdot \mathrm{erf}\left(\frac{x-b}{c}\right) + d
\end{equation}
to the falling edge, where $b$ represents the transition position. The DAC-to-PE conversion factor is obtained from a linear fit to the transition positions as a function of the corresponding PE number. To equalize the trigger sensitivity across the camera, the preamplifier gain of each channel is adjusted to achieve a common conversion factor.

\begin{figure}[t]
\centering
\includegraphics[width=\linewidth]{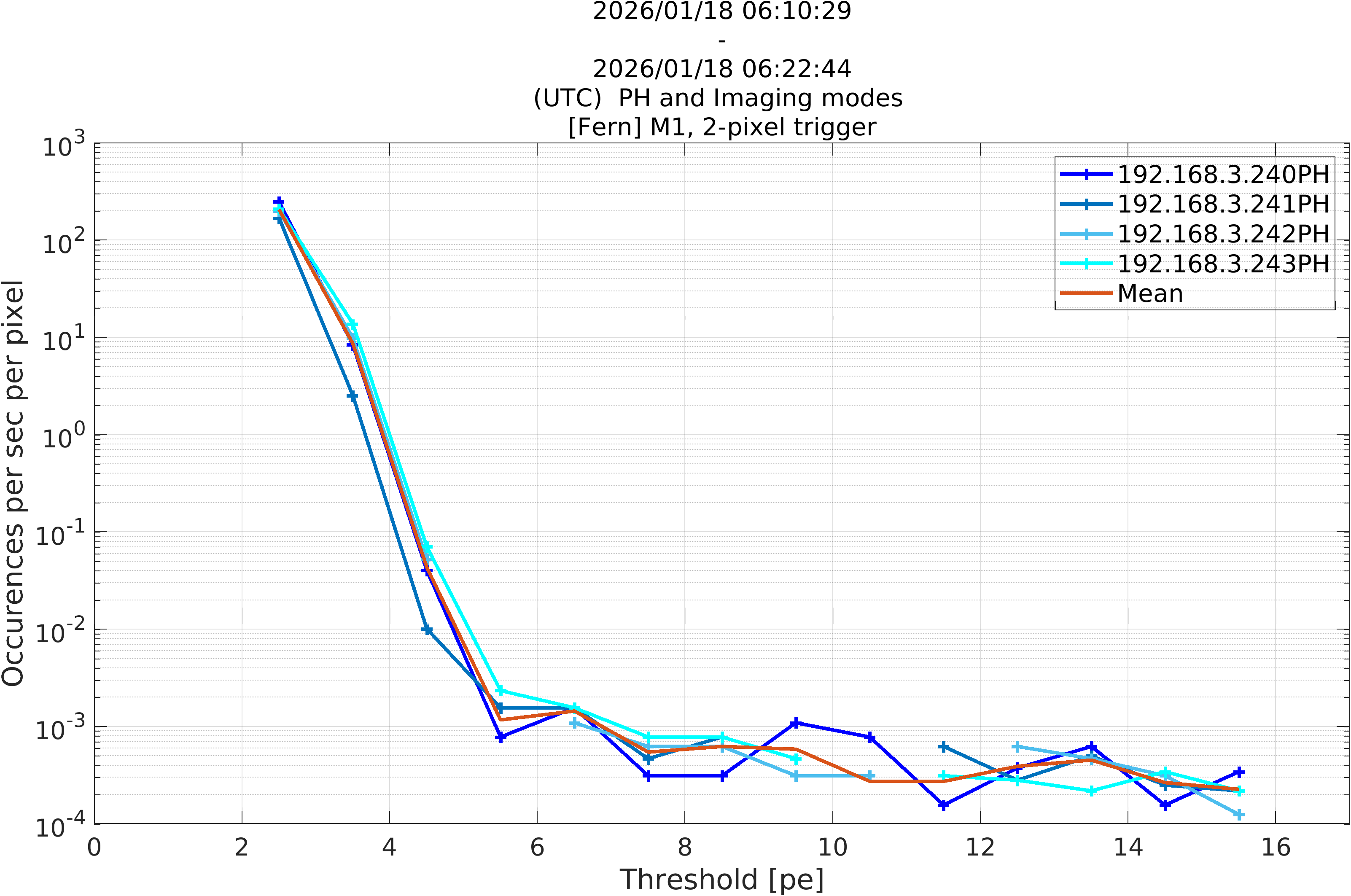}
\caption{On-sky bias curves used to determine the optimal trigger threshold for observations. The threshold is chosen to be as low as possible while suppressing triggers induced by the NSB.}
\label{fig:bias}
\end{figure}

The operating trigger threshold for observations is determined from on-sky bias curves (see \autoref{fig:bias}). To suppress accidental triggers, a two-pixel trigger is employed, requiring at least two channels within the same QUABO to exceed the configured threshold in coincidence. A threshold of 6.5 PE was selected as a compromise between low trigger thresholds and the suppression of NSB-induced triggers, yielding a stable trigger rate between 1.5 and 2.5 Hz throughout the night.

\subsection{Readout}

\begin{figure}[t]
    \centering
    \includegraphics[width=\linewidth]{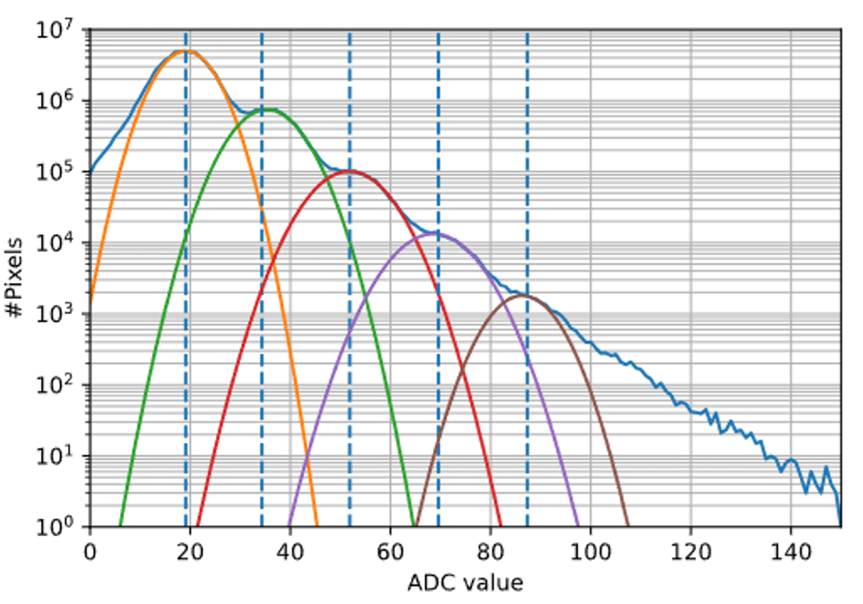}
    \caption{Finger spectrum of an individual SiPM pixel with Gaussian fits to the PE peaks at an overvoltage of 3 V.}
    \label{fig:spe}
\end{figure}

For each triggered event, the pulse amplitude of each pixel is recorded in ADC counts. The resulting amplitude distribution for an individual pixel exhibits a characteristic finger spectrum (see \autoref{fig:spe}). Each PE contribution appears as an approximately Gaussian peak, with decreasing peak heights and increasing widths towards higher PE numbers. Due to relatively large noise contributions, adjacent peaks are only partially resolved. The ADC-to-PE conversion factor is determined from a linear fit to the peak positions in ADC counts as a function of the corresponding PE number. Furthermore, the noise contributions can be estimated from the Gaussian widths $\sigma_N$, assuming a constant electronic noise contribution $\sigma_{\mathrm{el}}$ and independent gain fluctuations $\sigma_G$ for each PE:
\begin{equation}
    \sigma_N = \sqrt{\sigma_{\mathrm{el}}^2 + N \cdot \sigma_G^2}.
\end{equation}
The two contributions are estimated to be
\begin{equation}
    \sigma_{\mathrm{el}} \approx 3\,\text{ADC counts}, \quad
    \sigma_G \approx 4\,\text{ADC counts}.
\end{equation}

The finger spectrum can be obtained using two different methods. The first method uses a fixed trigger threshold of approximately 1 PE and a sufficiently long acquisition time to resolve several PE peaks, as shown in \autoref{fig:spe}. Alternatively, the spectrum can be reconstructed from the trigger threshold scan by combining amplitude distributions recorded at different thresholds to isolate individual PE contributions. The two methods yield different ADC-to-PE conversion factors of approximately 16 ADC counts/PE and 10 ADC counts/PE, respectively. This discrepancy may arise from the threshold-dependent sampling of the readout waveform and is subject to further investigation.

\section{Inter-QUABO Sampling Delay}

As described in \autoref{chap:signal}, the distribution of a trigger to the remaining three QUABOs introduces an additional sampling delay of approximately 10 ns relative to the locally triggered QUABO. This systematic effect was investigated under uniform illumination of the entire camera by recording the pulse amplitudes and trigger times. Under uniform illumination, all four QUABOs are expected to receive the same amount of light and have approximately equal trigger probabilities.

\begin{figure}[t]
\centering
\includegraphics[width=\linewidth]{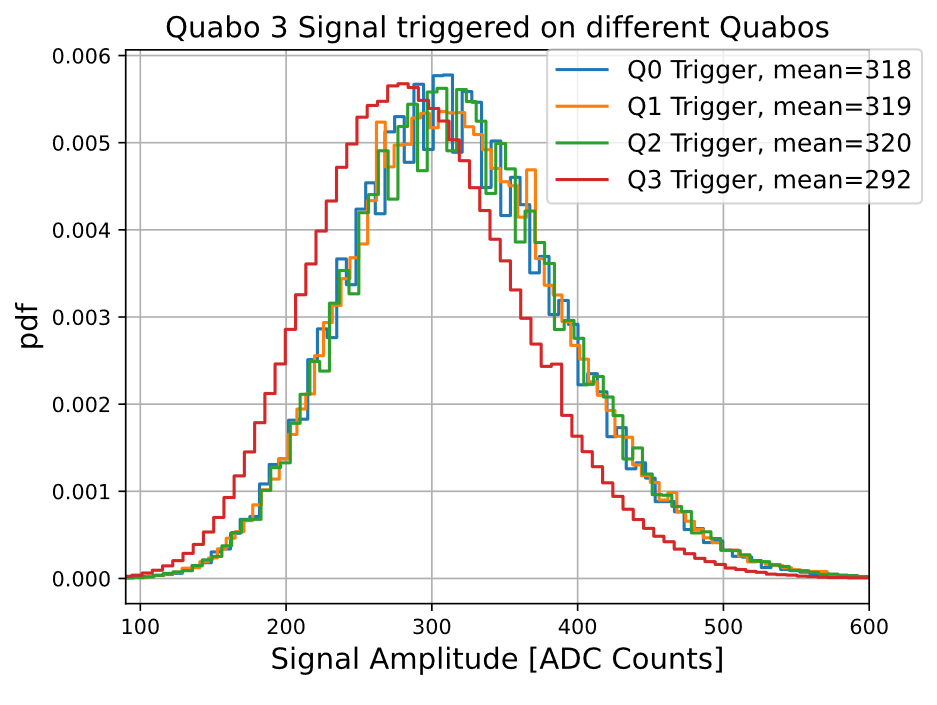}
\caption{Amplitude distributions recorded by QUABO 3 for triggers originating from each of the four QUABOs. Locally generated triggers yield approximately 10\% lower amplitudes due to the earlier sampling of the slow-shaped waveform.}
\label{fig:quabo}
\end{figure}

The amplitude distributions recorded by a single QUABO are compared for triggers originating from each of the four QUABOs, including itself (see \autoref{fig:quabo}). While the distributions for externally generated triggers overlap, locally generated triggers yield amplitudes approximately 10\% lower. This difference can be attributed to the trigger propagation delay, resulting in different sampling times along the slow-shaped waveform. Since the trigger times of all QUABOs are recorded, the identification of the triggering QUABO provides a basis for correcting this systematic effect.

The lower amplitudes observed for locally generated triggers indicate that the readout waveform is sampled on its rising edge rather than at its maximum. Sampling on the rising edge also introduces an amplitude-dependent systematic effect due to trigger time walk: larger pulses cross a fixed trigger threshold earlier, resulting in an earlier sampling time relative to the pulse maximum and consequently an underestimation of their peak amplitudes. Sampling closer to the waveform maximum reduces the sensitivity to such timing variations due to the smaller local gradient.

\section{Point Spread Function}

\begin{figure}[t]
    \centering
    \includegraphics[width=\linewidth]{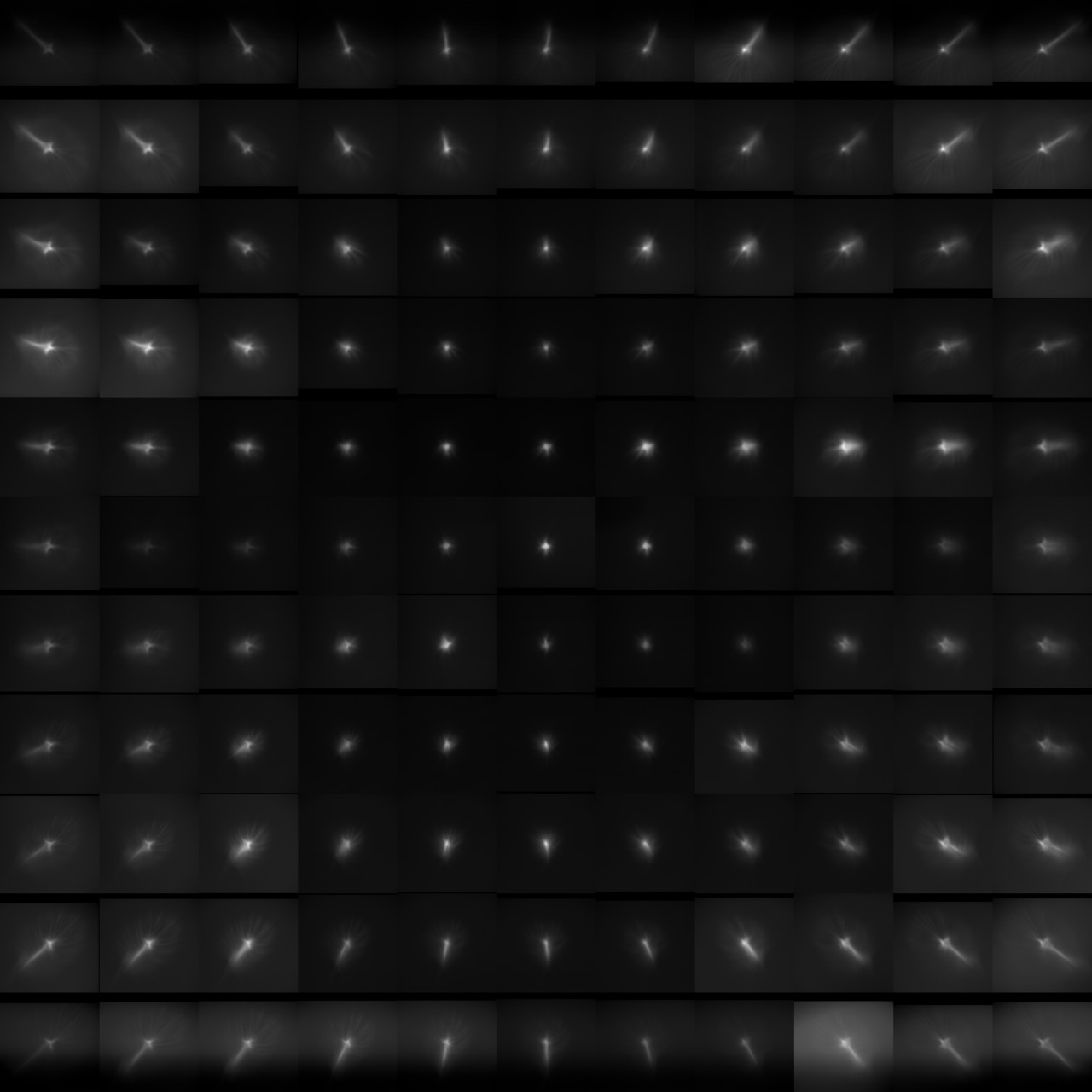}
    \caption{Measured PSF of the Fresnel lens using a blue LED and a CCD camera. The measurements cover the full FoV of the telescope in angular steps of $1^{\circ}$ along both axes.}
    \label{fig:psf}
\end{figure}

The point spread function (PSF) of the Fresnel lens was measured using a blue LED positioned at a distance of 5 m and a CCD camera to record the resulting images. The full FoV was scanned in angular steps of $1^{\circ}$ along both axes (see \autoref{fig:psf}). While the PSF is compact and approximately symmetric near the optical axis, it exhibits increasing radial elongation with increasing off-axis angle. Near the optical axis, the PSF is considerably smaller than the angular pixel size, making the spatial sampling of shower images primarily limited by the camera pixel size rather than the optical resolution. These measurements complement the development of an optical ray-tracing model of the Fresnel lens as part of a full telescope simulation chain.

\section{Conclusion and Outlook}

PANOSETI has successfully deployed four telescopes at Palomar Observatory, all of which are reliably acquiring data. Procedures for calibration, observations, and data quality monitoring have been established and tested. The calibration of the trigger and readout paths, the characterization of the optical performance, and the identification of readout-related systematic effects presented in this work provide a basis for improving the instrument response model and the reconstruction of atmospheric particle showers. Ongoing laboratory studies aim to further improve the understanding of the instrumental response and its associated systematic effects.

Current efforts focus on the detection of gamma-ray emission from the Crab Nebula \cite{Nick_gamma26} and the development of a comprehensive gamma-ray simulation pipeline incorporating a detailed instrument response model based on laboratory measurements. Initial studies targeting dark matter have already been conducted \cite{Sruthi_gamma26} and will be further pursued in future observations and analyses. Long-term plans include expanding the array to up to 30 telescope stations, alongside investigations of improved SiPMs and readout electronics.

\section*{Acknowledgments}
The PANOSETI program is a collaborative initiative
involving researchers and instrumentation teams from
institutions including UC San Diego, UC Berkeley, Harvard University, Caltech, Ruhr-Universität Bochum,
and the University of Delaware. It is made possible
through the generous support of Franklin Antonio
and the Bloomfield Family Foundation. Additional
support is provided by The Planetary Society and
the Bosack/Kruger Foundation (Harvard SETI), NSF
grant 1407804 and the Marilyn \& Watson Alberts SETI
Chair fund (UC Berkeley), the ERC Consolidator Grant
No. 101124914 (Ruhr-Universität Bochum), and the
General University Research Program (University of
Delaware). We gratefully acknowledge the staff and
programmatic support from the California Institute of
Technology (Palomar Observatory).

\printbibliography[title={References}]

\end{document}